\documentclass[%
reprint,
superscriptaddress,
 amsmath,amssymb,
 aps,
prl,
]{revtex4-2}
\usepackage[utf8]{inputenc}
\usepackage{xcolor}
\usepackage{orcidlink}

\usepackage{graphicx}% Include figure files
\graphicspath{{images/}}
\usepackage{dcolumn}% Align table columns on decimal point
\usepackage{bm}% bold math
\usepackage{hyperref}
\usepackage{soul}

\usepackage[normalem]{ulem}

\makeatletter
\DeclareRobustCommand{\equalcontrib}{%
  \frontmatter@footnote{These authors contributed equally to this work.}%
}
\makeatother

\begin{document}

%\preprint{APS/123-QED}
\title{The Role of a Multicenter Target in Hard Electron Scattering by Dressed Ions}%
%\title{Target-Structure Control of Hard Electron Scattering by Dressed Ions}% Force line breaks with \\

\author{S. Nanos\,\orcidlink{0000-0001-5428-3518}\equalcontrib}
 \email{stefanos.nanos@insp.jussieu.fr}
 \affiliation{
 Institut des Nanosciences de Paris, Sorbonne Université, CNRS, Campus Pierre et Marie Curie, 75005 Paris,  France
 }%Lines break automatically or can be forced with \\
\affiliation{
Tandem Accelerator Laboratory, INPP, NCSR “Demokritos”, GR-15310 Ag. Paraskevi, Greece
}

\author{M.A. Quinto\,\orcidlink{0000-0002-1598-9128}\equalcontrib}
\email{quinto@ifir-conicet.gov.ar}
\affiliation{
 Instituto de Física Rosario (CONICET-UNR) Bulevar 27 de Febrero 210 bis, 2000, Rosario, Argentina
}


\author{G. Spithakis}
\affiliation{
Goethe University Frankfurt, 60438 Frankfurt am Main, Germany
}%
%\affiliation{
%Technische Universität Darmstadt, 64289 Darmstadt, Germany
%}%
%\affiliation{
%Johannes Gutenberg University Mainz, 55099 Mainz, Germany
%}

\author{G. Savvakis} 
\affiliation{%
 Department of Physics, University of Ioannina, GR-45110 Ioannina, Greece
 }

\author{\linebreak T.J.M. Zouros\,\orcidlink{0000-0002-5124-2128}}
\affiliation{
 Department of Physics, University of Crete, GR-70013 Heraklion, Greece
}
 
\author{J.M. Monti\,\orcidlink{0000-0002-8652-4600}}
\author{R.D. Rivarola}
\affiliation{
 Instituto de Física Rosario (CONICET-UNR) Bulevar 27 de Febrero 210 bis, 2000, Rosario, Argentina
}

\author{E.P. Benis\,\orcidlink{0000-0002-5564-153X}}
\affiliation{%
 Department of Physics, University of Ioannina, GR-45110 Ioannina, Greece
 }


\date{\today}% It is always \today, today,

\begin{abstract}
We report on a target-induced reversal of the characteristic zero-degree binary-encounter electron (BEe) response in an extended molecular target. Absolute double-differential cross sections for electron emission in 9 MeV C$^{q+}$ ($q=3$--$5$) collisions with He and CH$_4$ show a striking target dependence: whereas helium exhibits the characteristic non-Rutherford charge-state dependence of dressed-ion collisions, methane recovers the Rutherford-like ordering of the BEe yield. Continuum distorted-wave calculations reproduce this contrasting behavior and indicate that the spatially extended multicenter electronic structure of CH$_4$ plays a central role in the reversal. These results show that localization of the hard electron–projectile encounter does not eliminate sensitivity to the target electronic structure, which can qualitatively alter the response to the screened projectile potential.

\end{abstract}

\maketitle

%%%%%%%%%%%%%%%%%%%%%%%%%%%%%%%%%%%%%%%%%%%%%%%%%%%%%%%%%%%%%%%%%%%%%%%%%%%%%%
%Introduction
%%%%%%%%%%%%%%%%%%%%%%%%%%%%%%%%%%%%%%%%%%%%%%%%%%%%%%%%%%%%%%%%%%%%%%%%%%%%%%

Hard collisions provide a particularly simple limit of complex collision dynamics. At large momentum transfer, the dynamics become dominated by a close encounter between the projectile and a single target electron. Binary-encounter electron (BEe) emission in fast ion–atom collisions provides a clean realization of this limit: a target electron undergoes a close collision with the projectile and, for forward emission, the process approaches backward elastic electron–ion scattering in the projectile frame~\cite{Lee90, Tau90}. This localization motivates an essentially two-body description in which the target enters primarily through the initial binding energy and momentum distribution of the active electron. For bare projectiles, scattering of the target electron from the projectile is Rutherford-like, giving rise to the expected scaling of the BEe yield with projectile charge. 
%The BEe regime has therefore long provided a stringent benchmark for sophisticated collision theories.

Yet this seemingly simple scattering limit proved unexpectedly sensitive to projectile electronic structure. Measurements with partially stripped ions, termed dressed, showed that the zero-degree BEe yield can increase as the projectile charge state decreases, contrary to expectations based on Rutherford scattering and conventional screening arguments~\cite{Ric90, Qui91}. This behavior was subsequently traced to the non-Coulombic part of the interaction between the dressed projectile and the target electron~\cite{Sch91}. 
%Related studies showed characteristic structures in the BEe peak, including oscillatory features associated with interference effects in electron scattering from screened projectiles~\cite{Kel89, Rei91}. 
These effects were further investigated for several atomic and diatomic molecular targets~\cite{Zou96,Esp23}, establishing the non-Rutherford-like scaling for dressed projectiles. However, polyatomic molecular targets offering a spatially extended, multicenter electronic environment, were not included in the investigations so far.

Extended molecular targets introduce an additional level of complexity into this otherwise local scattering picture. Their electrons occupy spatially distributed multicenter orbitals, so the active electron is no longer associated with a single compact scattering environment. This raises a more general question: to what extent can a hard collision still be described in terms of the projectile interaction alone when the electronic structure of the target extends over several atomic centers? Establishing whether target structure can qualitatively modify the scattering response therefore tests the limits of the local, two-body picture of hard electron scattering.

Beyond its fundamental interest, understanding whether the target structure shapes energetic-electron emission is relevant to the microscopic description of radiation damage. Although low-energy electrons receive particular attention because of their abundance and ability to induce molecular damage~\cite{Bou00s, Zhe08}, initially more energetic electrons undergo successive excitation and ionization events, generating further electrons of progressively lower energies and reactive species~\cite{Gar05, Ali12}. Their initial energy and angular distributions thus influence where the subsequent cascade deposits energy, motivating their inclusion in models of electron production and transport in biological media~\cite{Ver13, Ver15, Ver22}. Experiments further demonstrate that energetic electrons can induce DNA strand breaks~\cite{Bou00}. Therefore, resolving target-dependent effects in head-on collisions has potential practical relevance for energy transport and radiation chemistry in biological matter, which involves a variety of complex molecules.

In this Letter, we extend earlier studies on hard electron scattering to include multicenter targets, showing that the dressed-ion non-Rutherford response is not universal, but can be reshaped by the target electronic structure. We compare experimental absolute double-differential cross sections (DDCS) for zero-degree BEe electron production in 9 MeV C$^{q+}$ ($q=3$--$5$) collisions with He and CH$_4$ targets, keeping the projectile species, charge states, collision energy, and observation geometry unchanged. Helium exhibits the characteristic non-Rutherford charge-state dependence of dressed-ion collisions, whereas methane recovers the Rutherford-like ordering of the BEe yield. Continuum distorted-wave calculations using Moccia molecular orbitals capture the change in charge-state ordering near the CH$_4$ BEe peak, whereas a weighted atomic-orbital description does not, pointing to the importance of the initial molecular state. These results demonstrate that the spatial structure of a molecular target can modify the projectile charge-state dependence even in a hard, localized electron–projectile encounter.

%%%%%%%%%%%%%%%%%%%%%%%%%%%%%%%%%%%%%%%%%%%%%%%%%%%%%%%%%%%%%%%%%%%%%%%%%%%%%%
%Experiment
%%%%%%%%%%%%%%%%%%%%%%%%%%%%%%%%%%%%%%%%%%%%%%%%%%%%%%%%%%%%%%%%%%%%%%%%%%%%%%

The measurements were performed at the Atomic Physics Beamline of the 5.5-MV Tandem Van de Graaff accelerator facility at NCSR “Demokritos”~\cite{Har21}. Electron spectra were recorded at $0^\circ$ with respect to the projectile beam using a hemispherical deflection analyzer equipped with a four-element injection lens and a two-dimensional position-sensitive detector. Beams of 9 MeV C$^{q+}$ ions with $q=3-5$ were directed onto He and CH$_4$ gas targets introduced into a doubly differentially pumped gas cell. Beam intensities on target ranged from 1 to 10 nA, depending on the incident charge state, and target pressures between 10 and 20 mTorr were selected to ensure single-collision conditions. The spectrograph was operated in low-resolution mode, where  each spectrum spans an energy range of approximately 20\% of the tuning energy. To cover the broad BEe region, several partially overlapping energy windows were recorded and subsequently combined to obtain the DDCSs, following the procedure used in recent continuum-electron measurements with the same setup~\cite{Nan23}. Further details of the experimental setup and data-acquisition procedure are given elsewhere~\cite{Mad22}.
%Background spectra recorded without target gas were subtracted from the corresponding spectra recorded with target gas. Then, the resulting spectra were energy calibrated according to established energy-channel calibration relations, and the DDCSs were obtained as: 
%
%\begin{equation}
%DDCS_j\equiv \frac{d^2\sigma_j}{d\Omega dE_j}=\frac{N_j^e}{N_I \,L_{eff}\, n \,\Delta \Omega \,\Delta E_j \,T \,\eta} \; ,
%\label{eq:ddcs}
%\end{equation}
%
%where $N_j^e$ is the number of electrons detected in the channel $j$, $L_{eff}$ the effective length of the target gas cell, $N_{I}$ the number of ions collected in the Faraday cup, $n$ the density of the target gas, $\Delta \Omega$ the solid angle determined by the geometry of the lens entry aperture and its distance from the center of the target gas cell, $\Delta E_j$ the energy step per channel in the spectrum and $T$ the transmission of the analyzer determined by the three 90\% transmission meshes. The overall efficiency, $\eta$, was obtained from auxiliary BEe measurements from bare ion beams, yielding $\eta$~=~($50 \pm 5$). 

\begin{figure}[thb]
    \centering
    \includegraphics[width=0.49\textwidth]{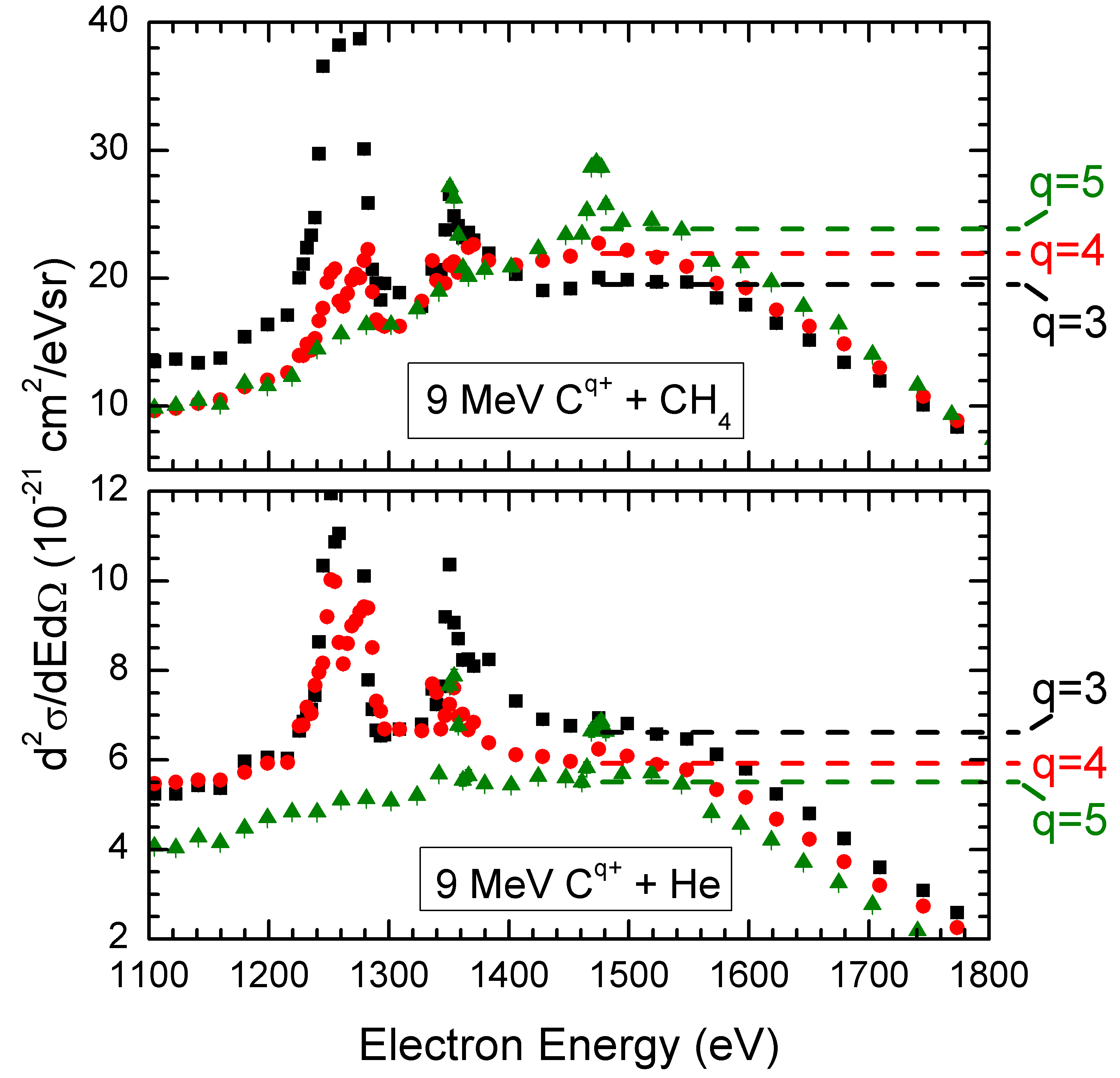}
    \caption{Experimental absolute DDCS measured at $0^\circ$ relative to the incident beam direction for collisions of 9~MeV C$^{q+}$ ions with CH$_4$ (upper panel) and He (lower panel). Black squares, red circles, and green triangles correspond to $q=3$, 4, and 5, respectively. Statistical uncertainties are included in the plotted symbols.}
    \label{fig:results-exp}
\end{figure}

In Fig.~\ref{fig:results-exp} we present the DDCS BEe measurements obtained for collisions of C$^{q+}$~($q=3$--$5$) beams with He and CH$_4$ targets. The narrow peaks superimposed on the broad BEe continuum arise from Auger decays of the projectile excited states corresponding to the $1s2l2l'$ configurations at approximately 1200--1300~eV, the $1s2lnl'$ and $2l2l'$ configurations at 1330--1420~eV, and the $2p3l'$ configurations at 1450--1500~eV. The relative intensities of these Auger structures depend on the target, the incident projectile charge state, and the initial-state composition of the beam~\cite{Ben18}. In particular, the He-like C$^{4+}$ beam contains both ground-state $1s^2\,{}^1S$ and metastable $1s2s\,{}^3S$ ions. This admixture influences the relative intensities of the superimposed Auger structures \cite{Mad20, Zhu24}. 

The broad BEe continuum shows a striking reversal of the projectile charge-state dependence between He and CH$_4$. For He, the yield around the BEe maximum increases as the incident projectile charge state decreases, with C$^{3+}$ producing the largest yield and C$^{5+}$ the smallest, consistent with the ordering established in previous measurements for partially stripped projectiles. For CH$_4$, this ordering is reversed: the continuum yield increases with increasing projectile charge state, following a Rutherford-like trend. The $\simeq$~15\% absolute uncertainty in the DDCSs is dominated by systematic contributions common to all charge states, which cancel in the charge-state comparison. The observed variation of the BEe-peak yield, approximately 20\% between C$^{3+}$ and C$^{5+}$ for both targets, substantially exceeds the statistical uncertainties, which are included in the plotted symbols. Furthermore, this reversal extends over a broad energy interval around the BEe maximum and is distinct from the superimposed Auger structures. Thus, even in the hard-collision regime associated with BEe emission, the target plays a decisive role in shaping the electron-emission spectrum. 

%%%%%%%%%%%%%%%%%%%%%%%%%%%%%%%%%%%%%%%%%%%%%%%%%%%%%%%%%%%%%%%%%%%%%%%%%%%%%%
%Theory & Discussion
%%%%%%%%%%%%%%%%%%%%%%%%%%%%%%%%%%%%%%%%%%%%%%%%%%%%%%%%%%%%%%%%%%%%%%%%%%%%%%

\begin{figure*}[thb]
    \centering
    \includegraphics[width=1\textwidth]{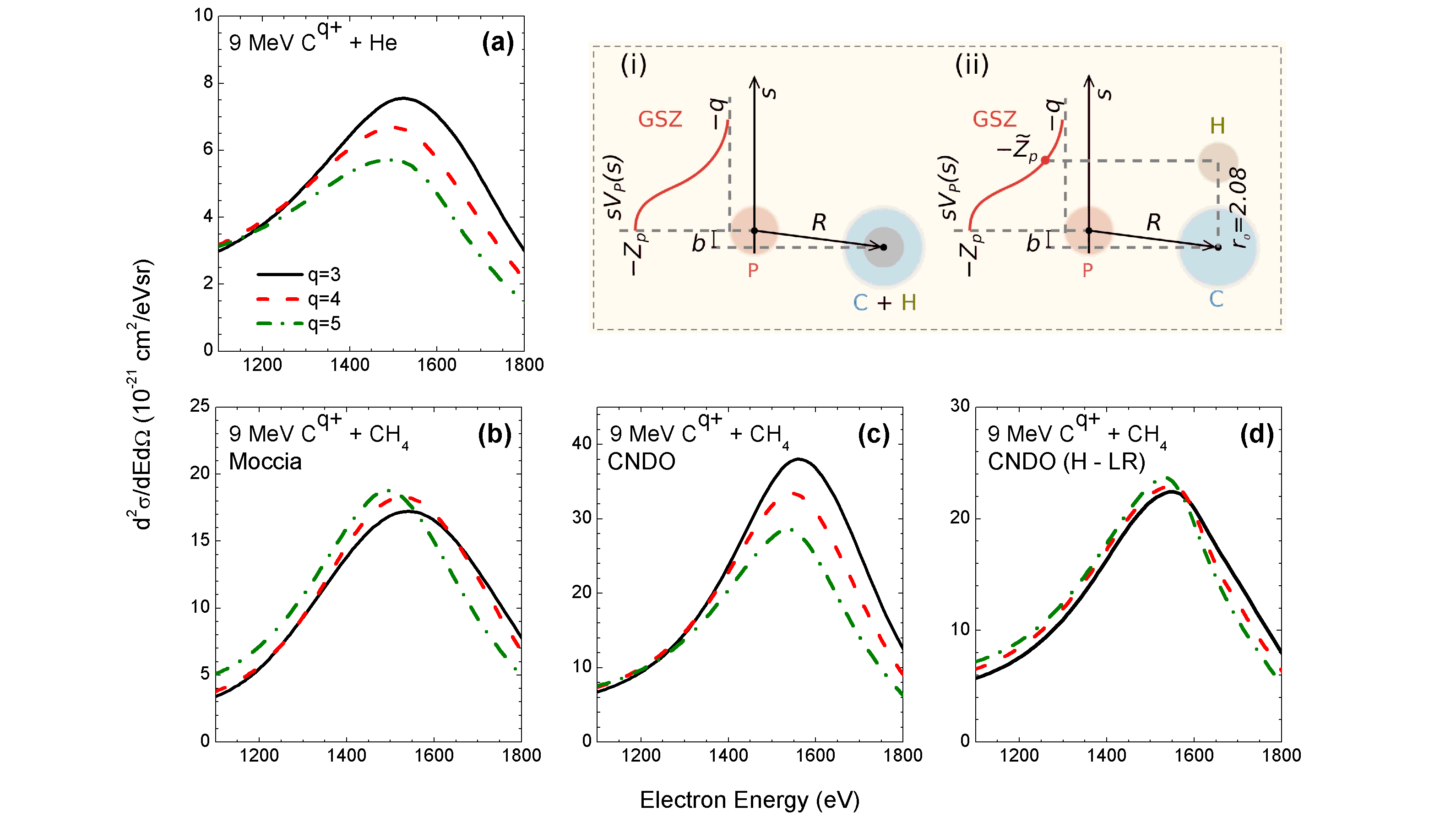}
    \caption{CDW calculations of the $0^\circ$ DDCS for 9-MeV C$^{q+}$ projectiles ($q=3-5$) on (a) He and (b)–(d) CH$_4$: (a) RHF wave functions; (b) Moccia orbitals; (c) CNDO; (d) CNDO with only the LR potential for H and the full screened potential for C. Black solid, red dashed, and green dashed-dotted curves correspond to $q=3$, 4, and 5, respectively. Inset: collision geometry in the (i) atomic and (ii) molecular CNDO descriptions; red curves schematically show $sV(s)$ for the GSZ potential.}
    %Question: rV(r) should become sV(s) for consistency?
    \label{fig:results-theor}
\end{figure*}

To investigate the origin of this reversal, we performed calculations based on the continuum distorted-wave (CDW) framework~\cite{Belkic1978,Fainstein1988,Fainstein1991}, extended to partially stripped projectiles~\cite{Monti2011}. Within the independent-electron model, ionization is described by a single active electron, while the rest of the electrons remain frozen in their initial orbitals during the collision. The projectile follows a straight-line trajectory, and its interaction with the active electron is represented by the Green–Sellin–Zachor (GSZ) potential~\cite{Szydlik1974},
\[
V_P(s)=-\frac{q}{s}
-\frac{Z_P-q}{s}\left[H\left(e^{s/d}-1\right)+1\right]^{-1},
\]
where \(s\) is the electron–projectile distance, \(Z_P\) and \(q\) are the projectile nuclear and net charges, respectively, and \(H\) and \(d\) are adjustable parameters tabulated in~\cite{Szydlik1974}. This potential explicitly separates the long-range Coulomb interaction, governed by \(q\), from a short-range contribution accounting for projectile screening. The corresponding GSZ parameters are given in Table~S1
of the Supplemental Material (SM)~\cite{SM}.

The target electronic structure enters through the initial bound states and their orbital energies. These are described using Roothaan–Hartree–Fock (RHF) wavefunctions for He~\cite{Clementi1974,Monti2013} and Moccia’s one-center molecular representation for CH$_4$~\cite{Moccia1964}. The final target continuum is represented by an effective Coulomb wave, with an orbital-dependent effective charge determined from the initial binding energy according to Belkić’s prescription~\cite{Belkic1979}. Initial- and final-state projectile distortions are included within the prior-CDW formulation~\cite{Monti2013,Monti2021}. The transition amplitude contains long- and short-range contributions associated with the two terms of the projectile potential. Details of the CDW calculations and target initial states
are provided in Secs.~SI--SIV of the SM~\cite{SM} (see also Refs.~\cite{SDRbook,Quinto2026,
Gravielle1992,Messiah1962,Pople1965a,Pople1965b,
Pople1966,Hoffmann1963} therein).

\begin{figure*}[thb]
    \centering
    \includegraphics[width=0.9\textwidth]{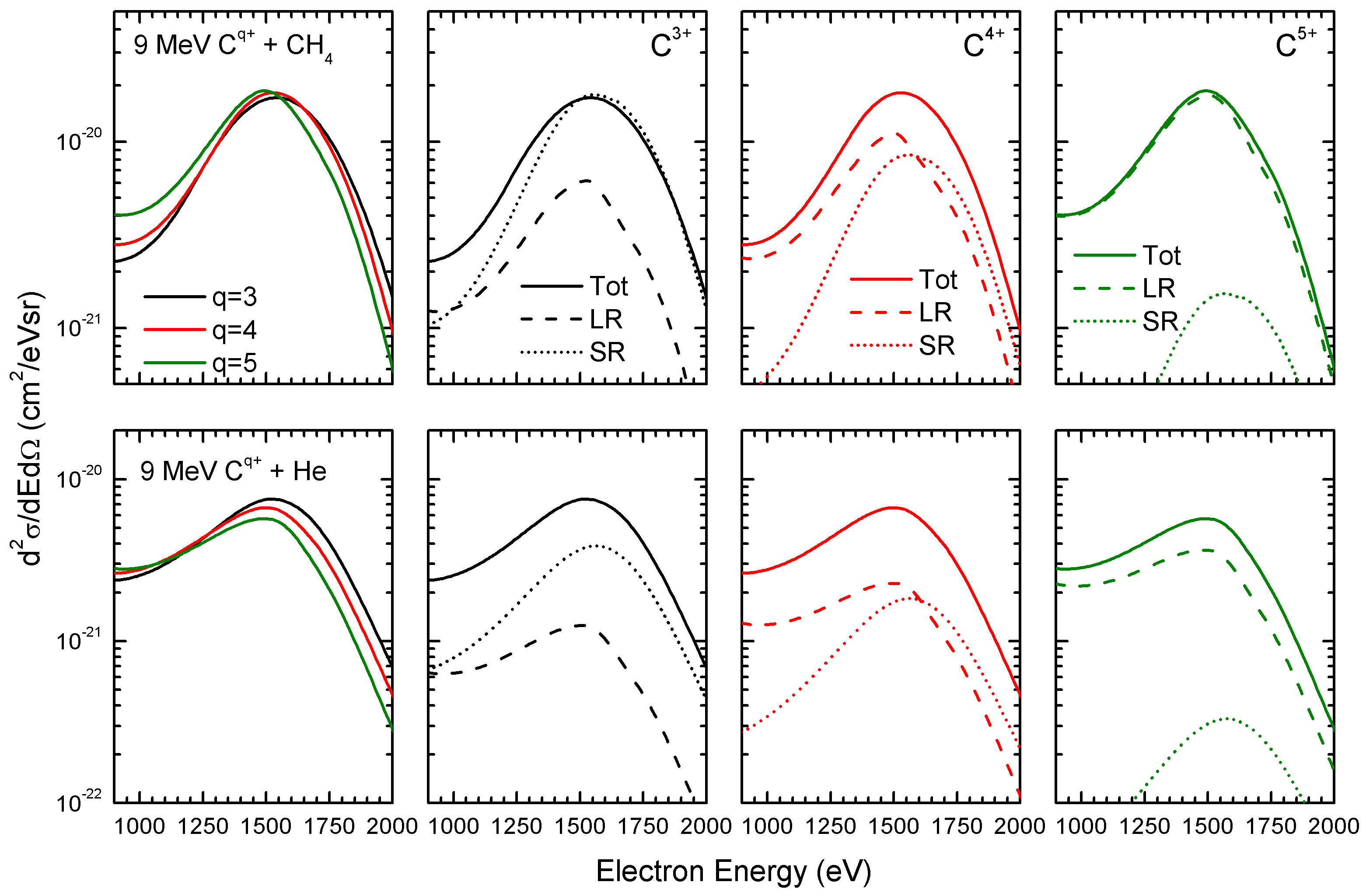}
    \caption{Long- and short-range contributions to BEe emission. CDW calculations of the zero-degree DDCSs for 9 MeV C$^{q+}$ ($q=3$–5) collisions with CH$_4$ (upper panels) and He (lower panels), using Moccia molecular orbitals for CH$_4$. The left panels compare the total calculated spectra for the three projectile charge states. The remaining panels show the results obtained with the full screened projectile potential (solid lines), its long-range Coulomb component (dashed lines), and its short-range component (dotted lines). }
    \label{fig:LRvsSR}
\end{figure*}

Figures~\ref{fig:results-theor}(a) and \ref{fig:results-theor}(b) show that the CDW calculations reproduce the observed contrast: for He the DDCS near the BEe maximum increases with decreasing charge state (non-Rutherford), while for CH$_4$ with Moccia orbitals the ordering is reversed (Rutherford-like), as measured. Interestingly, the calculated spectra recover a non-Rutherford ordering in the high-energy wing, qualitatively consistent with the trend suggested by the experimental data. Thus, the contrasting BEe behavior of the two targets, including its energy dependence, is captured within the same collision framework when their respective electronic structures are taken into account.

To gain further insight into the role of the molecular electronic structure, we also describe CH$_4$ within the complete neglect of differential overlap (CNDO) approximation \cite{Tachino2014}. In this approach, molecular orbitals are expressed as linear combinations of atomic orbitals represented by RHF wavefunctions \cite{Clementi1974}, and the molecular DDCS reduces to a weighted sum of the constituent atomic contributions, using the corresponding molecular-orbital binding energies. The corresponding orbital populations and binding energies are given in Table~S3 of the SM~\cite{SM}. In this approximation there is no bond charge, so the C and H contributions share a common center. The resulting density is spherically symmetric, and therefore, unlike for Moccia, no Euler-angle averaging is needed. As shown in Fig.~\ref{fig:results-theor}(c), this description fails to reproduce the experimentally observed Rutherford-like charge-state dependence, yielding instead a non-Rutherford ordering. The contrast with Moccia’s results demonstrates the sensitivity of the predicted reversal to the description of the molecular target.

The different charge-state orderings obtained with Moccia and CNDO descriptions raise the question of how the molecular initial state affects the response to the two components of the screened projectile potential. To explore this connection, we examine separately the long-range (LR) Coulomb and short-range (SR) contributions to the transition amplitude. The corresponding CDW calculations, presented in Fig.~\ref{fig:LRvsSR}, show opposing charge-state dependencies for both targets: the LR contribution follows a Rutherford-like ordering, whereas the SR contribution is enhanced for lower projectile charge states. However, their relative importance differs markedly between He and CH$_4$. While the SR contribution remains substantial in He, the LR contribution becomes increasingly prominent in CH$_4$, with the C$^{5+}$ spectrum nearly coinciding with the total result. It should be noted that the total cross section is proportional to $|T_{\rm LR}+T_{\rm SR}|^2=|T_{\rm LR}|^2+|T_{\rm SR}|^2
+2\,\mathrm{Re}(T_{\rm LR}T_{\rm SR}^{*})$, where the interference term depends on the relative phase of the two complex amplitudes and cannot be deduced from the separate LR and SR contributions alone. Fig.~\ref{fig:LRvsSR} should therefore be read as a qualitative analysis.

%{\color{red}Interestingly, the incoherent sum of the separate LR and SR cross sections exceeds the total DDCS around BEe maximum for CH$_4$, implying destructive interference~\cite{Mon08}. In addition, the opposite charge-state dependencies of these contributions expose how the two components of the screened projectile interaction respond differently to changes in the target electronic structure.} \sout{It should be noted that since the LR and SR amplitudes interfere, their individual cross sections do not add directly to the total. Nevertheless, the opposite charge-state dependencies of these contributions expose how the two components of the screened projectile interaction respond differently to changes in the target electronic structure.} 

The target-dependent balance between LR and SR contributions suggests that the spatial distribution of the target electrons influences their sensitivity to the screened projectile potential. 
%\sout{In particular, the extended tetrahedral geometry of CH$_4$ is seen to favor the LR interaction, providing strong evidence for the Rutherford-like behavior.} 
In particular, in the extended tetrahedral geometry of CH$_4$, the H displacement spreads the electron density away from the carbon center, so the electrons mainly feel the LR part of the projectile potential (see also Fig.~1 of the SM~\cite{SM}).
%This favors the Rutherford-like behavior and indicates that target geometry plays an important role even in hard collisions.

\begin{figure}[tbh]
    \centering
    \includegraphics[width=0.45\textwidth]{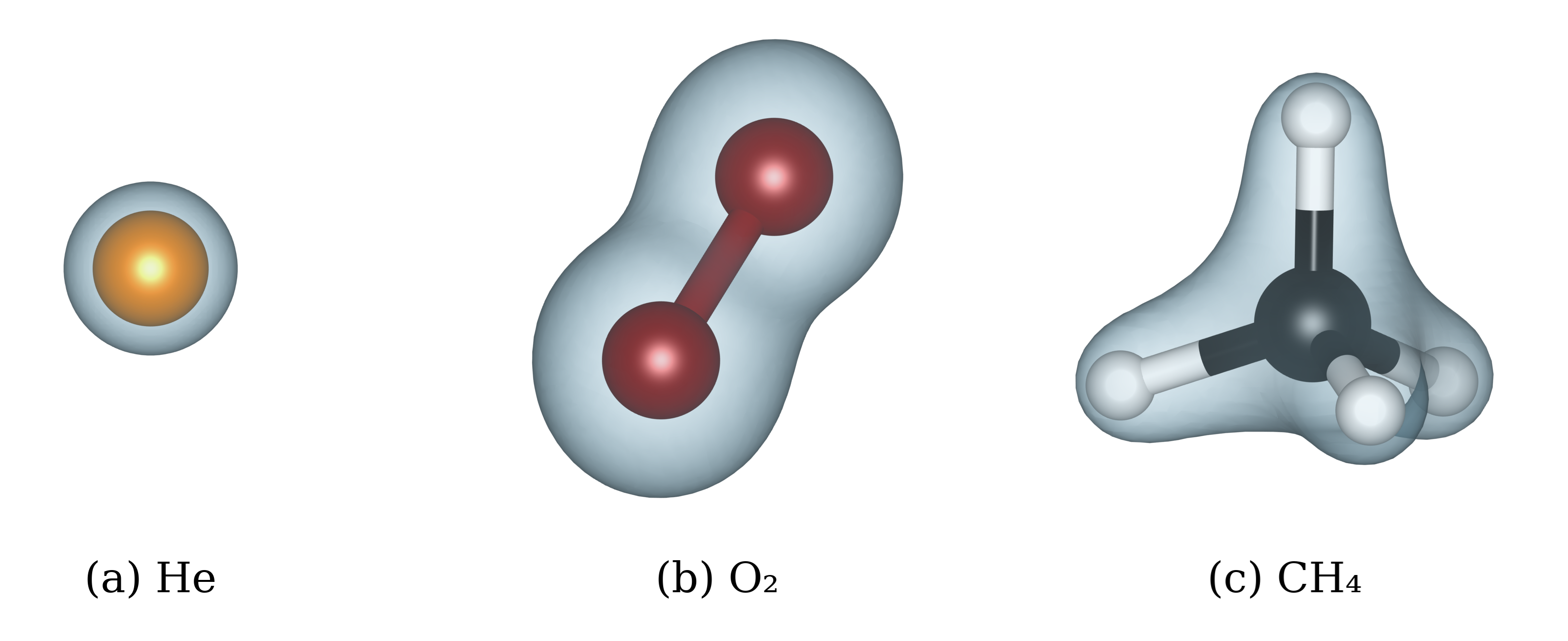}
    \caption{Comparison of the electron-density isosurfaces of (a) He, (b) O$_2$, and (c) CH$_4$, visualized using VESTA~\cite{Mom11}.}
    \label{fig:den}
\end{figure}

%The corresponding calculations, presented in the Supplemental Material, show that near the BEe maximum the LR contribution exhibits a Rutherford-like ordering, whereas the SR contribution exhibits the opposite trend, for both He and the molecular descriptions of CH$_4$. Although interference between these amplitudes prevents an additive interpretation of their separate cross sections, their contrasting charge-state dependencies suggest that the reversal reflects a change in the balance of the long- and short-range interactions.

In the CNDO calculation described above, the C and H contributions share a common center and sample the full projectile potential, as illustrated schematically in Fig.~\ref{fig:results-theor} inset~(i). For the small impact parameters relevant to the BEe peak, $b<0.1$ a.u., the projectile trajectory passes approximately through the target C center. In the actual molecule, however, the H centers are displaced from C by the C–H bond length, $r_0=2.08$~a.u. Figure~\ref{fig:results-theor} inset~(ii) illustrates how this displacement can place the H centers farther from the projectile trajectory, where the SR component is strongly suppressed. This is illustrated quantitatively in Fig.~S1 of the SM~\cite{SM}, which shows that at separations comparable to the C--H bond length the GSZ potentials have essentially reached their Coulomb limits.

To test whether reduced SR coupling to the H contributions can account for the reversal, we perform a modified CNDO calculation retaining only the LR projectile potential for H while preserving the full potential for C. The results, shown in Fig.~\ref{fig:results-theor}(d), recover the Rutherford-like increase of the BEe yield with projectile charge state, in agreement with the experimental trend. Accounting for the molecular size through this treatment of the constituent contributions thus restores the reversal absent from the common-center CNDO calculation, supporting an interpretation in which the molecular geometry dictates the relative importance of the LR and SR projectile interactions.

The role of the spatial distribution of the target electrons can be further illustrated by comparison with O$_2$, for which previous zero-degree BEe measurements with dressed projectiles showed the same non-Rutherford charge-state ordering as for atomic targets~\cite{Zou96}. Figure~\ref{fig:den} compares the electron-density isosurfaces of He, O$_2$, and CH$_4$, obtained using Gaussian~16~\cite{g16}. The electron-density isosurface of O$_2$ [Fig.~\ref{fig:den}(b)] forms a compact envelope enclosing two closely spaced, equivalent heavy centers, resembling in this respect the atomic distribution of He [Fig.~\ref{fig:den}(a)]. Such a compact electron distribution is consistent with the atomic-like interplay between the LR and SR contributions of the dressed-projectile potential and the resulting non-Rutherford ordering. In contrast, the electron-density isosurface of CH$_4$ [Fig.~\ref{fig:den}(c)] exhibits pronounced protrusions associated with the four peripheral H centers, located at a distance of approximately 2.08~a.u.\ from the C nucleus. Within the CNDO description, about 3.5 of the eight valence electrons are assigned to H$_{1s}$ orbitals (see Table~S3 of the SM~\cite{SM}). As supported by the modified CNDO calculations, the enhanced relative contribution of the LR interaction associated with these peripheral centers accounts for the Rutherford-like ordering observed for CH$_4$.

%%%%%%%%%%%%%%%%%%%%%%%%%%%%%%%%%%%%%%%%%%%%%%%%%%%%%%%%%%%%%%%%%%%%%%%%%%%%%%
%Conclusion
%%%%%%%%%%%%%%%%%%%%%%%%%%%%%%%%%%%%%%%%%%%%%%%%%%%%%%%%%%%%%%%%%%%%%%%%%%%%%%

In summary, we observe a target-induced reversal of the projectile charge-state dependence of zero-degree binary-encounter electron emission in collisions of dressed carbon ions with He and CH$_4$. CDW calculations reproduce the contrasting orderings and, together with a geometry-sensitive CNDO treatment, indicate that the spatial extent of the molecular target modifies the balance between long- and short-range projectile interactions. These findings show that localization of the hard electron–projectile encounter does not eliminate the influence of the surrounding molecular electronic structure. The characteristic charge-state response of dressed-ion scattering can therefore depend critically on the target, placing a physical limit on its transferability from atomic to molecular collisions. 

%%%%%%%%%%%%%%%%%%%%%%%%%%%%%%%%%%%%%%%%%%%%%%%%%%%%%%%%%%%%%%%%%%%%%%%%%%%%%%
%Acknowledgements
%%%%%%%%%%%%%%%%%%%%%%%%%%%%%%%%%%%%%%%%%%%%%%%%%%%%%%%%%%%%%%%%%%%%%%%%%%%%%%

\emph{Acknowledgments} -- We thank the personnel of “Demokritos” Tandem for their help with the experiment. S.N. acknowledges support from the European Union’s Horizon Europe research and innovation program through the Marie Skłodowska-Curie Actions under grant agreement No. 101204956. M.A.Q., J.M.M., and R.D.R. acknowledge support from the Consejo Nacional de Investigaciones Científicas y Técnicas de la República Argentina, through Project PIP 2021--3245. The theoretical results presented in this work have been obtained using the facilities of the CCT--Rosario Computational Center, a member of the High--Performance Computing National System (SNCAD, Secretaría de Innovación, Ciencia y Tecnología, Argentina).

\bibliography{biblio}% Produces the bibliography via BibTeX.

\end{document}

\title{Supplemental Material for\\
``The Role of a Multicenter Target in Hard Electron Scattering by Dressed Ions''}

\author{S. Nanos}
\thanks{These authors contributed equally to this work.}
\affiliation{Institut des Nanosciences de Paris, Sorbonne Universit\'e, CNRS, Campus Pierre et Marie Curie, 75005 Paris, France}
\affiliation{Tandem Accelerator Laboratory, INPP, NCSR ``Demokritos'', GR-15310 Ag. Paraskevi, Greece}
\author{M.A. Quinto}
\thanks{These authors contributed equally to this work.}
\affiliation{Instituto de F\'isica Rosario (CONICET-UNR), Bulevar 27 de Febrero 210 bis, 2000 Rosario, Argentina}
\author{G. Spithakis}
\affiliation{Goethe University Frankfurt, 60438 Frankfurt am Main, Germany}
%\affiliation{Technische Universit\"at Darmstadt, 64289 Darmstadt, Germany}
%\affiliation{Johannes Gutenberg University Mainz, 55099 Mainz, Germany}
\author{G. Savvakis}
\affiliation{Department of Physics, University of Ioannina, GR-45110 Ioannina, Greece}
\author{T.J.M. Zouros}
\affiliation{Department of Physics, University of Crete, GR-70013 Heraklion, Greece}
\author{J.M. Monti}
\affiliation{Instituto de F\'isica Rosario (CONICET-UNR), Bulevar 27 de Febrero 210 bis, 2000 Rosario, Argentina}
\author{R.D. Rivarola}
\affiliation{Instituto de F\'isica Rosario (CONICET-UNR), Bulevar 27 de Febrero 210 bis, 2000 Rosario, Argentina}
\author{E.P. Benis}
\affiliation{Department of Physics, University of Ioannina, GR-45110 Ioannina, Greece}

\maketitle

This Supplemental Material gives the details of the continuum distorted-wave (CDW)
calculations presented in the \MT. Sections~\ref{sec:model}--\ref{sec:targets} cover the calculations.
Section~\ref{sec:model} defines the collision model and the projectile potential,
Sec.~\ref{sec:cdw} the distorted waves and the prior-CDW transition amplitude, and
Sec.~\ref{sec:ddcs} the double-differential cross sections (DDCS).
Section~\ref{sec:targets} describes the initial states of the targets: He
(Sec.~\ref{sec:he}), and CH$_4$ in Moccia's one-center representation
(Sec.~\ref{sec:moccia}) and in the CNDO approximation (Sec.~\ref{sec:cndo}), including
the modified CNDO prescription used in Fig.~2(d) of the \MT.

%==============================================================================
\section{Collision model}
\label{sec:model}

The CDW theory was initially developed to study single electron capture, and later
single electron ionization, from H atoms by bare projectile impact~\cite{Belkic1978}.
It was extended to multielectronic targets by Fainstein \textit{et al.}~\cite{Fainstein1988,Fainstein1991}
(see also Ref.~\cite{SDRbook}), who showed that, within the independent electron model (IEM),
the multielectronic problem can be reduced to a monoelectronic one.
Later, Monti \textit{et al.}~\cite{Monti2011} extended the CDW theory to dressed projectiles
with nuclear charge $Z_P$ and net charge (degree of ionization) $q$.

Within the IEM, only one electron is active (the one to be ionized), whereas the passive
ones are assumed to remain frozen in their initial orbitals during the
collision~\cite{Fainstein1988}. The electronic Hamiltonian then reduces to
\begin{equation}
H_{el} = -\frac{1}{2}\nabla^2 + V_T(\bm{x}) + V_P(\bm{s}) + V_s(\bm{R}),
\label{H_single_elec}
\end{equation}
where $\bm{x}$ ($\bm{s}$) is the active-electron coordinate in the target (projectile)
reference frame and $V_T(\bm{x})$ is the one-electron target potential~\cite{Fainstein1988}.
Following Ref.~\cite{Monti2011}, the interaction $V_P(s)$ between the dressed projectile
and the active electron is represented by the two-parameter analytic
Green--Sellin--Zachor (GSZ) independent-particle model potential~\cite{Szydlik1974}, which
consists of a long-range Coulomb term plus a short-range term,
\begin{equation}
V_{P}(s) = \underbrace{-\frac{q}{s}}_{\text{LR}}
\;\underbrace{-\,\frac{Z_{P}-q}{s}\,\Big[H\big(e^{s/d}-1\big)+1\Big]^{-1}}_{\text{SR}},
\label{eq:potgsz}
\end{equation}
where $H$ and $d$ are adjustable parameters tabulated in Ref.~\cite{Szydlik1974}; the values
used for C$^{3+}$, C$^{4+}$, and C$^{5+}$ are listed in Table~\ref{tab:gsz}.
The labels LR and SR identify the long- and short-range contributions discussed in
connection with Fig.~3 of the \MT.
The projectile--target interaction $V_s(\bm{R})$ depends only on the internuclear
coordinate $\bm{R}$. In the straight-line impact-parameter approximation it contributes
only a phase factor that does not affect the electron dynamics~\cite{Fainstein1988,Quinto2026},
and it is therefore omitted.

The collision energy is 9~MeV (750~keV/u), corresponding to a projectile velocity
$v=5.48$~a.u. The GSZ parameters and the Sommerfeld parameter $\nu=q/v$ of the
initial-state distortion [Eq.~\eqref{inidist_cdw}] are listed in Table~\ref{tab:gsz}.

\begin{table}[h]
\caption{Projectile parameters for 9-MeV C$^{q+}$ ($Z_P=6$): GSZ parameters $d$ and $H$
of Eq.~\eqref{eq:potgsz}~\cite{Szydlik1974}, and $\nu=q/v$ with $v=5.48$~a.u.}
\label{tab:gsz}
\begin{ruledtabular}
\begin{tabular}{ccccc}
Projectile & $q$ & $d$ (a.u.) & $H$ & $\nu$ \\
\hline
C$^{3+}$ & 3 & 0.360 & 1.066 & 0.548 \\
C$^{4+}$ & 4 & 0.190 & 0.716 & 0.730 \\
C$^{5+}$ & 5 & 0.100 & 0.570 & 0.913 \\
\end{tabular}
\end{ruledtabular}
\end{table}

%==============================================================================
\section{Distorted waves and transition amplitude}
\label{sec:cdw}

In the CDW approximation the initial and final distorted waves are
\begin{align}
\chi_i^+(\bm{x},\bm{s},t) &= \phi_i(\bm{x})\, e^{-i\varepsilon_i t}\, \mathcal{L}_i^+(\bm{s}),
\label{dw_ini}\\
\chi_f^-(\bm{x},\bm{s},t) &= \phi_f(\bm{x})\, e^{-i\varepsilon_f t}\, \mathcal{L}_f^-(\bm{s}).
\label{dw_fin}
\end{align}
% exp(-i eps t) as in Tachino et al. 2014, Eqs. (8)-(9).
Here $\phi_i(\bm{x})$ and $\phi_f(\bm{x})$ are the electron wave functions of the initial
bound and final continuum states, with energies $\varepsilon_i$ and $\varepsilon_f=E_k=k^2/2$,
respectively, where $\bm{k}$ is the momentum of the ejected electron in the target frame
and $E_k$ its kinetic energy.
The initial bound states of He and CH$_4$ are described in Sec.~\ref{sec:targets}.

The final continuum state of the target is described by a hydrogen-like continuum
wave function for an effective Coulomb potential $-\tilde{Z}_T/x$,
\begin{equation}
\phi_f(\bm{x}) = \frac{1}{(2\pi)^{3/2}}\, e^{i\bm{k}\cdot\bm{x}}\,
N^{*}(\zeta)\, {}_1F_1\!\left[-i\zeta;1;-i\left(kx+\bm{k}\cdot\bm{x}\right)\right],
\label{phi_f}
\end{equation}
with $\zeta=\tilde{Z}_T/k$. The effective charge is chosen according to Belki\'{c}'s
criterion~\cite{Belkic1979}, $\tilde{Z}_{T}=\sqrt{-2n^2\varepsilon_{i}}$, where
$\varepsilon_{i}$ is the orbital energy and $n$ the principal quantum number of the
orbital (for CH$_4$, see Tables~\ref{tab:methan} and \ref{tab:methancndo}). The
normalization factor is $N(a)=e^{\pi a/2}\,\Gamma(1+ia)$, with $\Gamma$ the gamma function.

The initial and final projectile distortions are
\begin{align}
\mathcal{L}_i^+(\bm{s}) &= N(\nu)\,
{}_1F_1\!\left[i\nu;1;i\left(vs+\bm{v}\cdot\bm{s}\right)\right],
\label{inidist_cdw}\\
\mathcal{L}_f^-(\bm{s}) &= N^*(\xi)\,
{}_1F_1\!\left[-i\xi;1;-i\left(ps+\bm{p}\cdot\bm{s}\right)\right],
\label{findist_cdw}
\end{align}
where $\bm{v}$ is the projectile velocity, $\bm{p}=\bm{k}-\bm{v}$ is the momentum of the
ejected electron in the projectile frame, $\nu=q/v$, and $\xi=q/p$.

Following Refs.~\cite{Monti2013,Monti2021}, the prior version of the CDW transition
amplitude as a function of the impact parameter $\bm{b}$ reads
\begin{equation}
\mathcal{A}_{if}^{-}(\bm{b}) = -i\int_{-\infty}^{+\infty} dt\,
\Big\langle \chi_{f}^{-} \Big| \Big(H_{el}-i\frac{\partial}{\partial t}\Big) \Big| \chi_{i}^{+} \Big\rangle .
\label{eq:Aif_prior}
\end{equation}
This amplitude consists of two distinct contributions: the first associated with the long-range Coulomb term, and the second arising from the short-range contribution of the potential \cite{Monti2011}. Consequently, it can be written as	
\begin{equation}
	\label{eq:Aif_prior_as}
		\mathcal{A}_{if}^{-}(\bm{b}) = \mathcal{A}_{if}^{-\mathrm{(LR)}}(\bm{b}) + \mathcal{A}_{if}^{-\mathrm{(SR)}}(\bm{b}).
\end{equation}
The corresponding scattering matrix element as a function of the transverse momentum
transfer $\bm{\eta}$ is obtained from the two-dimensional Fourier transform
\begin{equation}
\mathcal{R}_{if}^{-}(\bm{\eta}) = \frac{1}{2\pi}\int d\bm{b}\;
e^{i\bm{\eta}\cdot\bm{b}}\,\mathcal{A}_{if}^{-}(\bm{b}).
\label{R_if}
\end{equation}
Owing to the form of Eq.~\eqref{eq:potgsz}, $\mathcal{R}_{if}^{-}$ consists of two terms,
corresponding to the long-range Coulomb and short-range parts of the projectile
potential~\cite{Monti2011}. Both are evaluated analytically by means of the Fourier-transform
(Nordsieck-integral) method~\cite{Gravielle1992}. The LR and SR curves of Fig.~3 of the
\MT\ are obtained by retaining only one of these two terms in Eq.~\eqref{R_if}.

%==============================================================================
\section{Double-differential cross sections}
\label{sec:ddcs}

For the He target and for the CNDO description of CH$_4$ (Sec.~\ref{sec:cndo}), the DDCS
as a function of the ejection energy $E_k$ and solid angle $\Omega_k$ is
\begin{equation}
\frac{d^2\sigma_i}{dE_k\, d\Omega_k} = k\int d\bm{\eta}\,
\big|\mathcal{R}_{if}^{-}(\bm{\eta})\big|^2 .
\label{DDCS_1}
\end{equation}
For Moccia's one-center description of CH$_4$, averaging over random molecular orientations
gives instead (Sec.~\ref{sec:moccia})
\begin{equation}
\frac{d^{2}\sigma_{i}}{dE_{k}\, d\Omega_{k}} =
\sum_{j,\,\mu_j}\;\sum_{j',\,\mu_{j'}} \mathcal{B}(j,j')\;
k\int d\bm{\eta}\;\mathcal{R}_{n_j l_j \mu_j}(\bm{\eta})\,
\mathcal{R}_{n_{j'} l_{j'} \mu_{j'}}^{*}(\bm{\eta}),
\label{eq:ddcsmoc}
\end{equation}
with $\mathcal{B}(j,j')$ given in Eq.~\eqref{eq:appbeta}.
For He and for Moccia's description of CH$_4$, the total DDCS is the sum over orbitals
weighted by their occupation numbers $N_{el_i}$,
\begin{equation}
\frac{d^{2}\sigma}{dE_{k}\, d\Omega_{k}} = \sum_{i} N_{el_i}\,
\frac{d^{2}\sigma_{i}}{dE_{k}\, d\Omega_{k}} .
\label{eq:ddcstot}
\end{equation}
In the CNDO description, the occupation numbers are already distributed among the atomic
orbitals through the populations of Table~\ref{tab:methancndo}, and the total DDCS is
given by Eq.~\eqref{eq:ddcscndo} below.
All cross sections are evaluated at $\theta_k=0^\circ$ with nonrelativistic kinematics.
Only target ionization is calculated. Projectile electron loss, which contributes mainly
around the electron-loss-to-continuum cusp at $E_k\simeq v^2/2\simeq 408$~eV, is not included.

%==============================================================================
\section{Target initial states}
\label{sec:targets}

\subsection{Helium}
\label{sec:he}
For He, the initial bound state $\phi_i$ and its energy $\varepsilon_i$ are given by
Roothaan--Hartree--Fock (RHF) wave functions~\cite{Clementi1974}.

\subsection{CH$_4$: Moccia's one-center description}
\label{sec:moccia}
In Moccia's approach~\cite{Moccia1964}, each molecular orbital (MO) $i$ of CH$_4$ is
constructed as a linear combination of Slater-type functions (STF) all referred to a
common origin located at the C nucleus,
\begin{equation}
\phi_{i}(\bm{x}) = \sum_{j=1}^{N} a_{n_jl_jm_j}\,\psi_{n_jl_jm_j}(\xi_{n_jl_jm_j},\bm{x}),
\end{equation}
where $a_{nlm}$ are the expansion coefficients associated with the quantum numbers
$(n,l,m)$ and $N$ is the number of STFs in the MO. Each STF reads
\begin{equation}
\psi_{nlm}(\xi_{nlm},\bm{x}) = R_{nl}(\xi_{nlm},x)\,S_{l}^{m}(\hat{x}),
\end{equation}
where $\xi_{nlm}$ is the Slater exponent, $R_{nl}$ the radial function, and $S_{l}^{m}$
a real spherical harmonic, which can be written in terms of complex spherical harmonics
$Y_{l}^{m}(\hat{x})$ as
\begin{equation}
S_{l}^{m}(\hat{x}) = b_{1,m}\,Y_{l}^{-|m|}(\hat{x}) + b_{2,m}\,Y_{l}^{|m|}(\hat{x})
+ b_{3,m}\,Y_{l}^{0}(\hat{x}),
\end{equation}
with
\begin{equation}
b_{1,m} = \left(\frac{m}{2|m|}\right)^{1/2}(1-\delta_{m,0}),\qquad
b_{2,m} = (-1)^{|m|}\,2\left(\frac{m}{2|m|}\right)^{3/2}(1-\delta_{m,0}),\qquad
b_{3,m} = \delta_{m,0},
\label{eq:appb}
\end{equation}
% b_{3,m} = delta_{m,0} as in Tachino et al. 2014, Eq. (26).
where $\delta_{i,j}$ is the Kronecker delta.

Since the molecules are randomly oriented in the experiment, an arbitrarily oriented
orbital is obtained by applying the rotation operator $\mathcal{D}(\alpha,\beta,\gamma)$,
with $(\alpha,\beta,\gamma)$ the Euler angles~\cite{Messiah1962}. Following
Tachino \textit{et al.}~\cite{Tachino2014}, the prior scattering matrix element can then be
written as
\begin{equation}
\mathcal{R}_{if}^{-}(\bm{\eta}) = \sum_{j=1}^{N}\sum_{\mu_j=-l_j}^{l_j} a_{n_j l_j m_j}
\Big[ b_{1,m_j}\mathcal{D}^{l_j}_{\mu_j,-|m_j|}(\alpha,\beta,\gamma)
+ b_{2,m_j}\mathcal{D}^{l_j}_{\mu_j,|m_j|}(\alpha,\beta,\gamma)
+ b_{3,m_j}\mathcal{D}^{l_j}_{\mu_j,0}(\alpha,\beta,\gamma)\Big]\,
\mathcal{R}_{n_j l_j \mu_j}(\bm{\eta}),
\label{eq:appc}
\end{equation}
where $\mathcal{R}_{nl\mu}(\bm{\eta})$ is an effective scattering matrix element for an
orbital with quantum numbers $(n,l,\mu)$ and $\mathcal{D}^{l}_{\mu,m}$ are the rotation
matrix elements. Averaging $|\mathcal{R}_{if}^{-}|^2$ over the Euler angles and using the
orthogonality of the rotation matrices yields Eq.~\eqref{eq:ddcsmoc}, with
\begin{equation}
\mathcal{B}(j,j') = \frac{1}{2l_j+1}\,
a_{n_j l_j m_j}\, a_{n_{j'} l_{j'} m_{j'}}
\Big[ \big(b_{1,m_j} b_{1,m_{j'}} + b_{2,m_j} b_{2,m_{j'}}\big)\,\delta_{|m_j|,|m_{j'}|}
+ b_{3,m_j} b_{3,m_{j'}} \Big].
\label{eq:appbeta}
\end{equation}
% Eqs. (S11),(S18) reproduce Tachino et al. 2014, Eq. (28).
The occupation numbers, principal quantum numbers $n$ used for the effective charge
$\tilde{Z}_T$, and orbital energies are listed in Table~\ref{tab:methan}.

\begin{table}[h]
\caption{Molecular orbitals of CH$_4$ in Moccia's one-center description~\cite{Moccia1964}:
occupation number $N_{el}$, principal quantum number $n$ used in $\tilde{Z}_T$, and orbital
energy $\varepsilon_i$.}
\label{tab:methan}
\begin{ruledtabular}
\begin{tabular}{cccc}
MO & $N_{el}$ & $n$ & $\varepsilon_{i}$ (a.u.) \\
\hline
$1a_{1}$    & 2 & 1 & $-11.1949$ \\
$2a_{1}$    & 2 & 2 & $-0.9204$ \\
$1t_{2z}$   & 2 & 2 & $-0.5042$ \\
$1t_{2x}$   & 2 & 2 & $-0.5042$ \\
$1t_{2y}$   & 2 & 2 & $-0.5042$ \\
\end{tabular}
\end{ruledtabular}
\end{table}

\subsection{CH$_4$: CNDO approximation}
\label{sec:cndo}
In the complete neglect of differential overlap (CNDO) approximation, originally developed
by Pople \textit{et al.}~\cite{Pople1965a,Pople1965b,Pople1966}, each MO is expressed as a
linear combination of atomic orbitals (see also Ref.~\cite{Tachino2014} for its use in
ionization calculations). The atomic orbitals are described here by RHF
wave functions~\cite{Clementi1974}. Within this framework, the DDCS of the molecule reduces
to a weighted sum of atomic-orbital DDCSs,
\begin{equation}
\frac{d^{2}\sigma}{dE_{k}\, d\Omega_{k}} = \sum_{i}\sum_{\alpha} c_{i\alpha}\,
\frac{d^{2}\sigma_{\alpha}}{dE_{k}\, d\Omega_{k}} ,
\label{eq:ddcscndo}
\end{equation}
where $\alpha$ runs over the atomic orbitals (C$_{1s}$, C$_{2s}$, C$_{2p}$, H$_{1s}$)
contributing to MO $i$, $c_{i\alpha}$ is the corresponding population, and each atomic DDCS per electron is computed from
Eq.~\eqref{DDCS_1} with the binding energy $\varepsilon_i$ of the MO. The effective charge
$\tilde{Z}_T$ is obtained from $\varepsilon_i$ and the principal quantum number of the atomic
orbital ($n=1$ for C$_{1s}$ and H$_{1s}$, $n=2$ for C$_{2s}$ and C$_{2p}$).
The populations and MO binding energies are given in Table~\ref{tab:methancndo}.

\begin{table}[h]
\caption{CNDO description of CH$_4$: atomic-orbital populations and binding energies
$\varepsilon_i$ of each MO~\cite{Hoffmann1963}.}
\label{tab:methancndo}
\begin{ruledtabular}
\begin{tabular}{ccc}
MO & Population $c_{i\alpha}$ & $\varepsilon_{i}$ (a.u.) \\
\hline
$1a_1$ & 2.000 C$_{1s}$ & $-10.6875$ \\
$2a_1$ & 1.133 C$_{2s}$ + 0.867 H$_{1s}$ & $-0.8419$ \\
$1t_2$ & 3.399 C$_{2p}$ + 2.601 H$_{1s}$ & $-0.4632$ \\
\end{tabular}
\end{ruledtabular}
\end{table}

\subsection{Modified CNDO calculation with long-range potential on H}
\label{sec:cndolr}
\begin{figure}[tbh]
    \centering
    \includegraphics[width=0.5\textwidth]{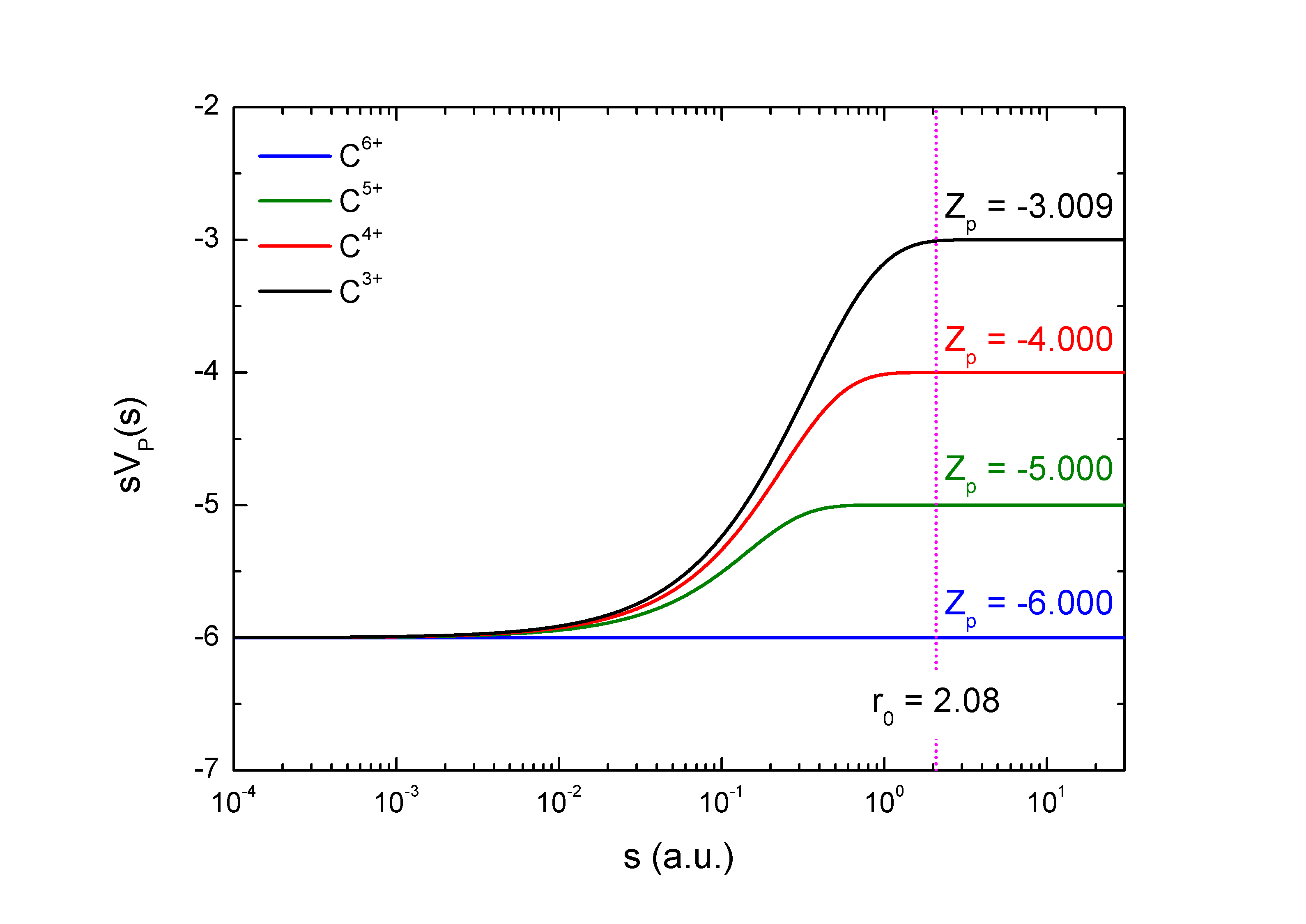}
    \caption{GSZ projectile potentials for C$^{q+}$ ($q=3$--$6$), shown as $sV_P(s)$ versus the electron--projectile distance $s$. The vertical dashed line marks the C--H bond length $r_0=2.08$~a.u., where the potentials have essentially reached their long-range Coulomb limits, $sV_P(s)\simeq -q$.}
    \label{fig:bond}
\end{figure}

In the calculation shown in Fig.~2(d) of the \MT, the C atomic-orbital contributions of
Table~\ref{tab:methancndo} are computed with the full GSZ potential of Eq.~\eqref{eq:potgsz},
whereas for the H$_{1s}$ contributions only its long-range Coulomb term, $-q/s$, is
retained, i.e., the SR term of $\mathcal{R}_{if}^{-}$ is dropped. This mimics the displacement of the H centers from the C center by the C--H bond length $r_0=2.08$~a.u. As shown in Fig.~\ref{fig:bond}, at separations comparable to this distance the GSZ potentials have essentially reached their Coulomb limits.

\bibliography{biblio.bib}